%% file: toi1859.tex
\documentclass[twocolumn, twocolappendix]{aastex7}
\usepackage{amsmath}
\usepackage{amssymb}
\usepackage{xspace}
\usepackage{siunitx}
\usepackage{newunicodechar}
\usepackage[dvipsnames]{xcolor}

\newcommand{\tess}{\emph{TESS}\xspace}
\newcommand{\kepler}{\emph{Kepler}\xspace}

\newcommand{\toi}{TOI-1859\xspace}
\newcommand{\toib}{TOI-1859\,b\xspace}

\newcommand{\UIUC}{Department of Astronomy, University of Illinois at Urbana-Champaign, Urbana, IL 61801, USA}
\newcommand{\NCSA}{Center for Astrophysical Surveys, National Center for Supercomputing Applications, Urbana, IL 61801, USA}
\newcommand{\Indiana}{Department of Astronomy, Indiana University, Bloomington, IN 47405, USA}

\shorttitle{Mass and Companion of TOI-1859\,b}
\shortauthors{Dong, Wang, \& Raetz}

\received{September 18, 2026}
\revised{November 30, 2026}

\submitjournal{AJ}

\graphicspath{{./}{figures/}}

\begin{document}

\title{An Eccentric and Misaligned Warm Jupiter with Evidence for a Perturbing Planet}

\author[orcid=0000-0002-3610-6953,gname=Jiayin,sname=Dong]{Jiayin Dong}
\affiliation{\UIUC}
\affiliation{\NCSA}
\email[show]{jdongx@illinois.edu}

\author[orcid=0000-0002-7846-6981,gname=Songhu,sname=Wang]{Songhu Wang}
\affiliation{\Indiana}
\email{sw121@iu.edu}

\author[orcid=0000-0002-2190-3319,gname=Manfred,sname=Raetz]{Manfred Raetz}
\affiliation{privat observatory Herges-Hallenberg (Germany)}
\affiliation{Bundesdeutsche Arbeitsgemeinschaft für veränderliche Sterne e.V. (BAV), Germany}
\email{mraetz.herges@stiller-berg.de}

\begin{abstract}
TOI-1859\,b is a 63.5-day warm giant on an eccentric orbit that is misaligned with its host star's spin axis by at least $39\pm3$ degrees. The planet has no previous mass measurement. Using newly collected radial-velocity (RV) measurements obtained with NEID, we measure its mass ($M_p = 0.62^{+0.15}_{-0.16}\,M_{\rm Jup}$) and refine its eccentricity ($e = 0.524^{+0.064}_{-0.062}$). TOI-1859\,b also exhibits transit-timing variations (TTVs) of $-12$ to $+26$\,minutes over a 2500-day baseline of \emph{TESS} and ground-based observations, suggesting the existence of a perturber.
Although the perturber solutions are highly degenerate, joint constraints from the TTVs, RVs, and dynamical stability suggest that the perturber is most likely to be an outer eccentric giant planet mutually inclined with planet b at $\sim1$--2\,au. Perturbers interior to TOI-1859\,b fit the TTVs less well but cannot be ruled out.
The dynamically excited architecture of the system favors planet--planet scattering as its origin, making TOI-1859 an example of the outcome of scattering in warm-Jupiter systems.
\end{abstract}

\keywords{\uat{Exoplanet dynamics}{490} --- \uat{Extrasolar gaseous giant planets}{509}}

\section{Introduction}

A coherent dynamical picture of warm Jupiters is beginning to emerge from several independent observational trends. 
Their eccentricity distribution clusters into distinct low- and high-eccentricity populations \citep{Dong23, Fairnington26}.
Eccentricity also correlates with planet mass and host-star metallicity. Lower-mass warm Jupiters ($\lesssim 2\,M_{\rm Jup}$) tend to have lower eccentricities, whereas more massive planets ($\gtrsim 2\,M_{\rm Jup}$) are preferentially found on more eccentric orbits \citep{Gupta24}.
In addition, warm Jupiters orbiting metal-rich stars tend to have higher eccentricities than those around metal-poor stars \citep{Dawson13, Alqasim25, Morgan25, Morgan26}.
Stellar obliquities provide an additional dimension to this picture. Warm Jupiters around single stars tend to be spin-orbit aligned even if they have substantial eccentricities \citep{Rice22, Wang24, Espinoza25}.

Local planet–planet scattering has been proposed as a promising framework for unifying these otherwise distinct observations.
Scattering among giant planets can generate the observed eccentricity distribution of warm Jupiters \citep{Anderson20}, while the preference for eccentric systems around metal-rich stars is naturally connected to the enhanced formation of multiple giant planets in metal-rich disks \citep{Dawson13}. 
More recently, population-level dynamical studies have shown that the same scattering framework can reproduce both the observed mass--eccentricity relation and the stellar-obliquity distribution of warm Jupiter systems \citep{Dong26, Esposito26}.

If warm Jupiters have experienced planet--planet scattering, surviving companions should be present in at least some systems.
Indeed, RV surveys have found that close-in giant planets, including both hot and warm Jupiters, are positively correlated with the presence of long-period giant companions \citep{Bryan16, Zhu22, Li26}. However, the inferred average giant-planet multiplicity is only $\sim1.6$ \citep{Zhu22}, lower than the multiplicities commonly produced in scattering experiments.
This result may suggest that giant-planet systems are born with a range of intrinsic multiplicities, i.e., the number of giant planets in a system before any dynamical evolution, with a substantial fraction of systems being single or low multiplicity to trigger strong planet--planet interactions.

The strongest statistical constraints on nearby companions of warm Jupiters come from the \kepler sample.
Direct transit search of 27 \kepler warm Jupiters showed that roughly half have nearby companions, mostly of sub-Jovian sizes \citep{Huang16}.
The survival of these nearby, small companions suggests that these systems are unlikely to have experienced strong scattering. 
If such systems indeed make up a significant fraction of the warm-Jupiter population, it suggests that strong scattering cannot be the origin of all warm Jupiters.
A full-baseline \kepler TTV search of a sample of 51 systems found a companion fraction of $\geqslant 70\pm16\%$ after taking account of the TTV detectability \citep{Wu23}.
The result provides further evidence for a high multiplicity of warm Jupiter systems. The nature of the perturber inferred from TTVs can be degenerate and needs to be studied case to case. A TTV signal alone can be consistent with either a nearby, resonant perturber or a distant, massive perturber, and the latter supports a scattering outcome.
The \tess sample of warm-Jupiter candidates has grown to at least a few times the size of the \kepler sample, although companion detection is more complicated and still highly incomplete because of the limited observing baseline and gaps between sectors
(see recent efforts by \citealt{Trifonov21, Bozhilov23, Hobson23, Trifonov23,  Brahm25, Eberhardt25, Jull25, Maciejewski25, Vitkova25, Mihaylov26, Mireles26, Nabbie26, Naponiello26}).

In this work, we characterize \toib and investigate the nature of the companion responsible for its detected TTV signal. \toib was previously found to be a warm, giant planet with an eccentric and spin-orbit misaligned orbit ($e = 0.57^{+0.12}_{-0.16}$, $\lambda = 38.9^{+2.8}_{-2.7}\arcdeg$; \citealt{Dong23}). The RVs available at the time were insufficient to constrain its mass, and its eccentricity was instead inferred from the photoeccentric effect. In this work, we use new RVs to constrain the mass and eccentricity of \toib. Motivated by the detected TTVs in this system, we model the TTVs and RVs to map the allowed parameter space of a perturbing companion.
This paper is organized as follows. We describe the new observations in Section~\ref{sec:obs} and present our transit and RV analyses in Section~\ref{sec:modeling}. We constrain the properties of the potential companion in Section~\ref{sec:companion} and discuss the implications in Section~\ref{sec:discussion}.

\section{Observations} \label{sec:obs}

\subsection{Previous Observations}
\toib is a warm Jupiter with confirmed planetary nature. The initial discovery was made based on
10 \tess transit light curves from Cycles 2, 4, and 5 between 2019 and 2022;
two ground-based transit light curves obtained with LCOGT at McDonald Observatory and the Observatory of the Mount (OPM); 
speckle imaging with Gemini-North/\`{}\!Alopeke;
reconnaissance RVs from the Tillinghast Reflector Echelle Spectrograph (TRES) at Whipple Observatory and the Automated Planet Finder (APF) at Lick Observatory; 
and a Rossiter-McLaughlin (RM) effect measurement with WIYN/NEID at Kitt Peak National Observatory \citep{Dong23}.

TTV signal was not detected in \cite{Dong23}. The 10 transits used in their analysis were obtained before the TTV curve began to show significant curvature.
The unmodeled TTVs do not affect the RM-effect result because the RM observation was obtained before the TTV curvature became significant and was taken simultaneously and modeled jointly with a high-SNR \tess transit.

The mass of \toib was not constrained. Only three TRES observations were obtained, and the APF RVs were not precise enough to detect planet b's signal, likely because of the host star's faintness and rotational broadening.
The orbital eccentricity of \toib was inferred from the photoeccentric effect via \tess transit light curves.

\subsection{New TESS Photometry}
\tess obtained new observations of \toi in Cycles 6 and 7 from December 2023 to December 2024.
The combined data now has a baseline of $\sim1900$ days and include 16 transits of \toib (15 full transits and one partial transit). 
To our knowledge, with these new observations, \cite{Jull25} first reported the detection of TTVs in \toib, followed by \cite{Naponiello26}. Both detections came from systematic searches for TTVs among TOIs.
We search the \toi \tess light curves for additional transit signals besides \toib and do not identify any.

We use the 2-minute cadence SPOC light curves \citep{Jenkins16} in our analysis.
The transit near $t = 3503.7$ in Sector 80, where $t = \mathrm{BJD_{\rm TDB}}-2\,457\,000$, was masked in the SPOC light curve due to scattered-light contamination.
This transit was retained in the 200-second cadence QLP light curve \citep{Huang20a, Huang20b}, which we use for this event. Despite that correlated noise is present near ingress, the transit quality is sufficient to constrain the mid-transit time using a Gaussian process (GP) to model the correlated noise.
A partial transit is present near $t = 2678.4$. We exclude it from the analysis due to its limited constraining power on the mid-transit time.


\subsection{New Ground-Based Photometry}
Two full transit events were detected on UTC April 8, 2026 and August 13, 2026 at a private observatory in Herges-Hallenberg, central Germany (51$\arcdeg$ N, 11$\arcdeg$ E).
The observations were taken with a 28-cm telescope (SCT 280 / 1870) equipped with a Moravian Instruments G2-1600 detector.
The April observation was taken in an Astrodon ExoPlanet-BB filter and lasted 8.3 hours. The August observation was taken in an Rc filter and lasted 5.5 hours.
Two-minute exposures were used in both observations.
The differential photometric data were detrended using \texttt{AstroImageJ 6.0.5} \citep{Collins17} with the ETD algorithm.
A median photometric precision of 758 ppm per exposure was achieved on the April night, and 1133 ppm per exposure was achieved on the August night.
The data are publicly accessible through the VarAstro website (var.astro.cz).
The two ground-based transit detections extend the TTV baseline from \tess by 600 days to a total of 2500 days.

\subsection{New NEID RVs}
We obtained high-precision RV observations of \toi with NEID on 14 nights between 2023 and 2026. We present the RV measurements in Table~\ref{tab:neid_rv_full}.
On each observing night, we obtained either one 30-minute exposure or two 15-minute exposures, except on one night when only one 15-minute exposure was obtained.
\toi is a bright F dwarf with $V = 10.3$, but has a relatively large projected rotational velocity ($v\sin i = 13.1 \pm 0.5~\mathrm{km~s^{-1}}$), which limits its achievable RV precision.
For the 30-minute exposures, the median RV uncertainty is $9.2~\mathrm{m~s^{-1}}$.

The observations span three NEID eras (eras 5, 6, 7). The transition from era 5 to era 6 followed engineering work in summer 2024 that improved LFC photonic crystal fiber. The transition from era 6 to era 7 followed a failure of the temperature control system.
Consequently, we include an independent RV offset for each era in our modeling.
Because the observations span three eras, long-term RV signals are largely degenerate with the inter-era offsets, precluding a meaningful search for long-period companions.
Similarly, the RM-effect data taken in 2022 (NEID era 4) are not used in this analysis. Modeling them requires a separate RV offset and does not help constrain long-term RV trends.

\section{Characterizing TOI-1859\,\lowercase{b}} \label{sec:modeling}

\subsection{Transit Modeling}
We jointly model the 15 transits of \toib from \tess and two transits from the Herges-Hallenberg observatory.
\tess transit light curves are trimmed to about four times the transit durations before and after the transit. 
We model each transit with a limb-darkening transit model plus an Mat\'ern-3/2 GP to account for correlated noise.
We fix the orbital period at $P = 63.4832$ days while allowing the mid-transit time of each transit to vary to model TTVs.
We adopt the photoeccentric approach of \cite{Dawson12}, in which the transit velocity is parametrized through the stellar density assuming a circular orbit. At a fixed orbital period, $v_{\rm circ} \propto \rho_{\rm circ}^{1/3} P^{-1/3}$. The comparison between the posterior of $\rho_{\rm circ}$ and the posterior of $\rho_\star$ from independent SED and isochrone modeling constrains the joint posterior of $e$ and $\omega$.

The parameters shared among all transits are the stellar density assuming a circular orbit $\rho_{\rm circ}$, the impact parameter $b$, and the planet-to-star radius ratio $R_p/R_\star$. We adopt log-uniform priors on $\rho_{\rm circ}$ and $R_p/R_\star$ and a uniform prior on $b$.
One set of quadratic limb-darkening parameters $\{u_1, u_2\}$ \citep{Kipping13} is used for the \tess transits, and one for each of the two ground-based transits since they were taken in different filters.
Individual parameters for each transit include the mid-transit time $t_{i}$ with a uniform prior, white-noise jitter term, Mat\'ern-3/2 GP amplitude, and GP correlation timescale with log-uniform priors.

We implement the model using the \texttt{exoplanet} package \citep{exoplanet:joss}, built on \texttt{PyMC} \citep{pymc2023}. We sample the posterior using four chains, each with 5000 tuning steps and 3000 draws, and adopt a target accept rate of 0.95.
The chains converged with no divergences, Gelman-Rubin statistics of $\hat{R} < 1.01$, and bulk effective sample sizes greater than 2000 for all parameters.

As a code comparison (see more details in Appendix~\ref{sec:code-comp} and Table~\ref{tab:benchmark}), we compare the transit modeling results from \texttt{exoplanet} + \texttt{celerite2} \citep{exoplanet:joss, celerite2} with those from \texttt{jaxoplanet} + \texttt{tinygp} \citep{jaxoplanet:joss, tinygp}. Two sets of implementations produce consistent results; however, the latter is about a factor of two slower, mainly due to the slower GP evaluation with \texttt{tinygp}.

\begin{figure}[ht!]
    \centering
    \includegraphics[width=\linewidth]{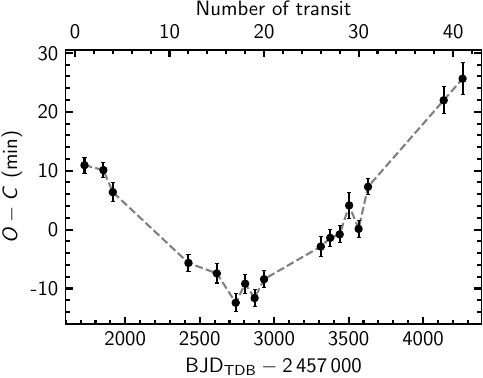}
    \caption{Transit-timing variations of \toib. A linear ephemeris $t = T_0 + P \times N$ is fitted to the mid-transit times, where $N$ is the number of transit. The $O - C$ residuals represent the difference between observed mid-transit times ($t_i$) and the linear ephemeris predictions ($t$): $O - C = t_i - t$.}
    \label{fig:ttv}
\end{figure}

\input{tables/midts}

\subsubsection{Transit-Timing Variations}
Table~\ref{tabl:midts} shows the inferred mid-transit times and the $O-C$ relative to a linear ephemeris. Other posteriors from the transit fit are summarized in Table~\ref{tabl:params}.
The best-fit linear ephemeris has an average orbital period of $P = 63.48435 \pm 0.00015$ days and a reference mid-transit time of $T_0 = 2\,458\,662.64761 \pm 0.00332$ BJD$_{\rm TDB}$. The $O-C$ values vary from $-12.4$ to $+25.6$ minutes over the $\sim2500$-day baseline. With a median mid-transit time uncertainty of 1.5 minutes, the TTV signal is detected at high significance.

Figure~\ref{fig:ttv} presents the $O-C$ as a function of time and transit epoch. The TTVs show a sinusoidal variation, but the TTV period is highly degenerate given the current baseline.
The generalized Lomb-Scargle (GLS) analysis \citep{Zechmeister09} shows that periods beyond $\sim2500$ days are broadly preferred.
\tess is scheduled to observe the target again in Cycle 9 from May to September 2027 in Sectors 117--121. The observations are expected to cover two more transits of \toib and extend the baseline to $\sim2900$ days.
The extended baseline may capture the turnover in the TTV signal predicted by the solutions discussed in Section~\ref{sec:companion}, helping to determine the TTV period.

We do not identify a plausible alternative explanation for the TTV signal other than the dynamical perturbation from an additional companion.
First, the TTV signal is unlikely to be due to stellar activity. The TTV signal is detected at high significance after accounting for correlated noise in the light curves with GP models and propagating the resulting uncertainties into the mid-transit time measurements. The light curves show tentative rotational modulation at a period of $\sim5.6$ days, although this signal is not consistently recovered across all sectors \citep{Dong23}. 
Even if this tentative modulation is associated with stellar rotation, its timescale is much shorter than the minimum period preferred by the TTV signal, $P_{\rm TTV} \gtrsim 2500$ days.
Second, neither GR apsidal precession nor tidal evolution can explain the TTV signal. \toib a 64-day warm Jupiter with $a \sim 0.34$~au and $e \sim 0.5$. GR apsidal precession operates on a timescale of Myr and produces a timing shift of only several seconds over the observational baseline. Tidal evolution at this orbital separation $a/R_\star \sim 54$ is also expected to be too weak to produce the TTV signal.
Third, a stellar companion is unlikely to be responsible for the observed TTVs. \toi has a candidate stellar companion with a projected distance of $\sim2360$~au, but such a distant companion would be too weakly coupled to \toib to generate the TTVs. Similarly, the light-travel time effect (LTTE) would be on the scale of seconds, far too small to explain the TTVs of tens of minutes. In addition, speckle imaging with \`{}\!Alopeke rules out early M-dwarfs or more massive stellar companions at separations of $\sim20$~au to 200~au \citep{Dong23}. The new NEID RVs show no significant residuals after removing the 64-day orbit of \toib, strongly disfavoring any close-in stellar companion that may produce the observed TTVs.
With these considerations, we interpret the TTVs as being generated by an undetected, planetary-mass companion in the \toi system.

\subsubsection{Transit-Duration Variations}
We search for transit-duration variations (TDVs) of \toib in \tess data. 
Because \toib is found to be spin-orbit misaligned, a mutually inclined perturber, if exists, could produce TDVs through nodal precession. Despite that, we find no evidence for TDVs in current data.
Following the parametrization of \cite{Dawson20}, we apply a non-centered Normal hierarchical prior to the impact parameter of each transit, $b_i$, with population mean $\bar b$ and scale $\gamma$.
Compared to an independent prior on $b_i$ for each transit, this hierarchical parametrization avoids bias in the inferred transit-to-transit impact-parameter variation introduced by the $b$--$\rho_{\rm circ}$ degeneracy.
The scale $\gamma$ parametrizes the magnitude of impact-parameter variation among transits.
Adopting the transit model described above but with this impact-parameter parametrization, we run the MCMC and find a population-level mean impact parameter of $\bar{b} = 0.627^{+0.077}_{-0.044}$ and a scale of $\gamma < 0.0039$ at 95\% confidence, consistent with no TDV detection.

\begin{figure*}[ht!]
    \centering
    \includegraphics[width=\textwidth]{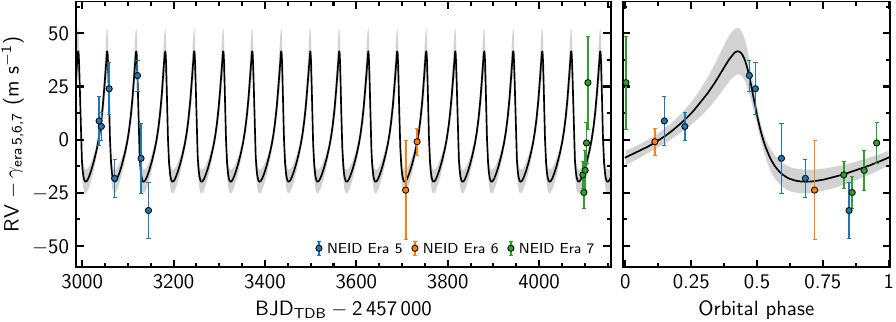}
    \caption{NEID radial velocities of TOI-1859 over the full baseline (left) and phase-folded on planet b's orbital period (right). Observations are colored by NEID eras after subtracting the per-era RV offsets. The median RV model (black) and its 68\% credible interval (gray) are overplotted.}
     \label{fig:rv}
\end{figure*}

\subsection{Radial-Velocity Modeling}
We model the 14 NEID RVs of \toi. 
We begin with a GLS analysis on the multi-era NEID data. Since each era has its own RV offset, we use the \texttt{LombScargleMultiband} in \texttt{astropy} \citep{VanderPlas15, Astropy22} to derive the periodogram. Era 6 is not included in the analysis because it has only two observations.
The 64-day signal corresponding to planet b is identified, along with its 2:1 and 3:1 harmonics at $P/2$ and $P/3$, as expected from the planet's high eccentricity.
We do not detect any other significant signals. Long-period signals with low amplitudes, if present, would be largely absorbed by the inter-era RV offsets. We thus assume that the RV variation is primarily produced by planet b and model the RVs with a single-planet model.

The RV model is built based on the results of the transit modeling. 
We adopt priors on $P$ and $T_0$ from the linear ephemeris fit and the impact parameter $b$ from the transit modeling.
We also fold in the photoeccentric constraint from $\rho_{\rm circ}$ and the independently determined stellar density $\rho_\star$ to infer $e$ and $\omega$, despite that the RVs carry significantly more information on the eccentricity vector than the transit data.
We assume a uniform prior on the eccentricity $e$ and a von Mises prior on the argument of periapse $\omega$, with $\kappa = 10^{-8}$ such that it is effectively a uniform angular prior on the circle.
We adopt a log-uniform on the planet mass $M_p$ from $0.01$ to $50\,M_{\rm Jup}$. 
For each NEID era, we adopt a uniform prior on the RV offset $\gamma_{\rm era5,6,7}$ from $-100$ to $100\,\mathrm{m\,s^{-1}}$.
Lastly, we use a log-uniform prior on the RV jitter $\sigma_{\rm jit}$ from $0.1$ to $100\,\mathrm{m\,s^{-1}}$, which is globally added in quadrature to the RV uncertainties.
We build the RV model using \texttt{exoplanet} and sample the posterior with four chains, each with 5000 tuning steps and 3000 posterior draws, as in the transit modeling.
All chains converge with no divergences, $\hat{R} < 1.01$, and effective sample sizes are greater than 2000 for all parameters.

Figure~\ref{fig:rv} shows the NEID RVs subtracting the per-era offsets. The median RV model and its 68\% credible interval are shown. Table~\ref{tabl:params} summarizes the RV fit results.
\toib is found with a mass of $M_p = 0.615^{+0.146}_{-0.155}\,M_{\rm Jup}$, confirming its giant planet nature, and an eccentricity of $e = 0.524^{+0.064}_{-0.062}$, consistent with the result from the previous photoeccentric analysis.

\input{tables/params}

\section{Constraints on Companion \lowercase{c}} 
\label{sec:companion}

Given that \toib is on a dynamically excited orbit, its companion may have also been dynamically excited. Motivated by this possibility, we search for companion c over a wide range of masses, orbital eccentricities, and inclinations.
The constraints on companion c come mainly from the TTV signal and are expected to be highly degenerate because neither its period nor its mass is known. However, the absence of a significant RV signal and the requirement of dynamical stability with \toib can substantially reduce the allowed parameter space of companion c.

We search for the solutions of companion c that can reproduce the observed TTV signal of \toib using the \texttt{jnkepler} package \citep{jnkepler}.
Because the TTVs provide little additional constraint on the mass and orbital parameters of \toib, we fix the mass, eccentricity, and argument of periapse of \toib inferred from the RV fit, and the inclination and longitude of the ascending node of \toib from the transit and RM-effect fits. The host-star mass is fixed at $M_\star = 1.287$\,$M_\odot$.
We let the period of \toib vary by up to $\pm 0.05$~day and its reference transit epoch by five times the fitted uncertainty reported in Table~\ref{tabl:midts}.
Because little prior information is available for companion~c, we search over broad parameter bounds.
We allow the companion's mass to range from $0.01\,M_\oplus$ to $500\,M_{\rm Jup}$ and its period from 1 to $10\,000$~day, both sampled logarithmically. We sample the eccentricity and argument of periapse through $e\cos\omega_c$ and $e\sin\omega_c$, each ranging from $-0.9$ to $0.9$, the cosine of the inclination from $-1$ to $1$, the longitude of the ascending node from $-\pi$ to $\pi$, and the mean anomaly from $-\pi$ to $\pi$.
The TTV model has 9 free parameters, 7 for companion c and 2 for \toib, constrained by 17 mid-transit times.

\begin{figure*}[ht!]
    \centering
    \includegraphics[width=\linewidth]{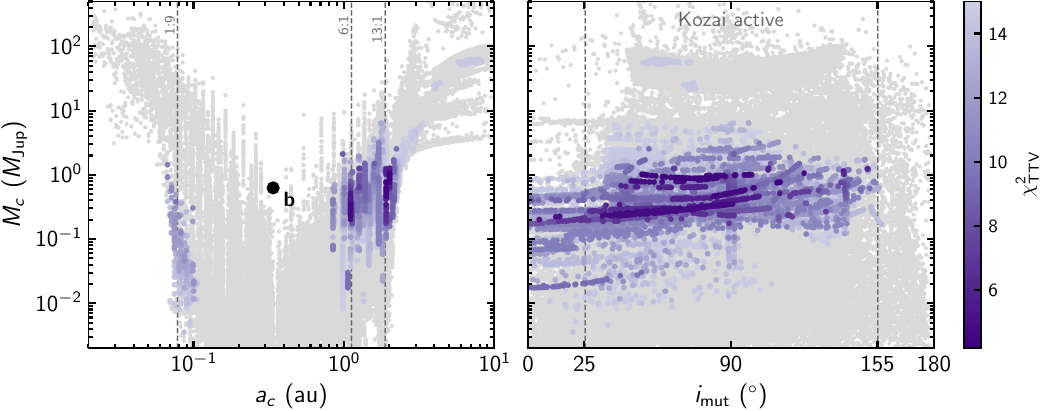}
    \caption{Companion c TTV solutions with $\chi_{\rm TTV}^2 < 15$. Solutions rejected by the stability, RV, and TDV tests are shown in grey dots. The survived solutions are colored in purple by their $\chi_{\rm TTV}^2$. Our analysis suggests that companion c is either an outer Jovian planet at $\sim1$--2 au or an inner sub-Jovian planet near $\sim0.1$ au.}
    \label{fig:companion}
\end{figure*}

We search for companion solutions using \texttt{scipy}'s \texttt{curve\_fit}. For each trial, we randomly initialize the system parameters within the bounds described above and optimize them using the trust-region reflective (\texttt{trf}) algorithm.
We repeat the search $2\times10^{6}$ times for a companion exterior to \toib and $8\times10^{5}$ times for an inner companion.
In total, we find 741 thousand solutions with $\chi_{\rm TTV}^2 < 30$ with repeats. The minimum $\chi_{\rm TTV}^2$ is 1.4, although the solution is later found to be dynamically unstable. 
About 1 thousand solutions have $\chi_{\rm TTV}^2 < 5$, 23 thousand have $\chi_{\rm TTV}^2 < 10$, and 200 thousand have $\chi_{\rm TTV}^2 < 15$.
These solutions span a wide range of periods and planet masses. Here we report solutions with $\chi_{\rm TTV}^2 < 15$, as they have described all representative groups of TTV solutions.

Figure~\ref{fig:companion} shows the companion c solutions identified in our search. The TTV solutions are highly degenerate, but most solutions are rejected by the dynamical stability test, the RV constraints, or the TDV constraints, shown in grey dots.
We reject companion c solutions using the following criteria:
\begin{itemize}

    \item Solutions that fail the stability criterion of \citet{Petrovich15} $a_{\rm out}(1-e_{\rm out})/[a_{\rm in}(1+e_{\rm in})] > 2.4[\max(\mu_{\rm in},\mu_{\rm out})]^{1/3}(a_{\rm out}/a_{\rm in})^{1/2}+1.15$ are rejected as they would lead to orbit crossing.

    \item For distant, massive companions ($P_c/P_b>10$ and $M_c>10\,M_{\rm Jup}$) with large mutual inclinations, we calculate the maximum eccentricity $e_{\rm max}$ induced by eccentric Lidov--Kozai oscillations \citep{vonZeipel10,Lidov62,Kozai62,Naoz16}. Solutions with $a_b (1-e_{\rm max}) < 2.7\,r_{\rm Roche}$ are rejected, as they would drive planet b within the stellar Roche limit.

    \item For $P_c < 100$ days, solutions with an RV amplitude greater than $30\,{\rm m\,s^{-1}}$ are rejected, as such a signal should have been detected in the NEID Era 5 observations.
    
    \item For $P_c > 100$ days, solutions are rejected if the  RV variations among NEID Eras 5, 6, and 7 exceed $30\,{\rm m\,s^{-1}}$, as they would produce inter-era RV offsets larger than those inferred from the data.

    \item Solutions in which planet b's impact parameter changes by more than 0.1 are removed since they would generate a detectable transit-duration variation.

\end{itemize}
Twenty-two thousand solutions that pass the RV, TDV, and stability tests are shown in purple and colored by their $\chi^2_{\rm TTV}$ in Figure~\ref{fig:companion}, with darker purple indicating lower $\chi^2_{\rm TTV}$ and better fits.
The surviving solutions mainly fall into two categories: outer Jovian companions at $\sim1$--2 au and inner sub-Jovian companions near $\sim 0.1$ au.
The outer solutions are statistically favored and have a global minimum $\chi^2_{\rm TTV}$ of 4.2. In comparison, the best inner companion solution has $\chi^2_{\rm TTV}$ of 10.6, which is still a reasonable fit.

The outer solutions are mainly found at $a_c \sim 1$--2~au with period ratios $P_c / P_b$ between 4 and 15. Planet~c masses range from Neptune-mass to super-Jupiter masses,eccentricities from nearly circular to 0.7, and mutual inclinations from coplanar to retrograde.
The best solutions cluster near the 6:1 and 13:1 commensurabilities, shown as grey lines in Figure~\ref{fig:companion}. Jovian-mass perturbers are preferred at both commensurabilities.
Additional solutions are found near $n:1$ commensurability, as expected from the TTV resonance-comb degeneracy \citep[e.g.,][]{Veras11, Yahalomi26}.
The inner solutions are found near 0.1 au with period ratios $P_b / P_c$ between 7 and 11. Planet~c often have sub-Jovian masses and low eccentricities $e_c < 0.4$.

\begin{figure}
    \centering
    \includegraphics[width=\columnwidth]{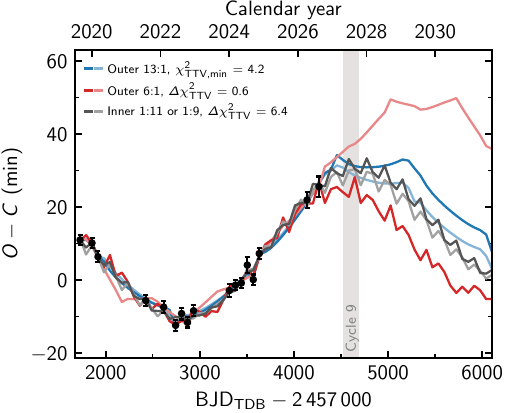}
    \caption{A subset of the TTV solutions and their predictions for the next five years. A turnover is predicted during \tess Cycle 9, which can be used to validate or eliminate many solutions, although a general degeneracy is still expected without detection of the second planet.}
    \label{fig:ttv_pred}
\end{figure}

Since the mutual inclination is largely unconstrained and may affect dynamical instability, we run \emph{N}-body simulations for the best 100 distinct outer-companion solutions and the best 20 distinct inner-companion solutions. Each solution is integrated for 1 Myr using the \texttt{IAS15} integrator in \texttt{REBOUND} \citep{Rein12, Rein15}.
6 of the 20 inner-companion solutions are stable. Most of the unstable solutions lead the inner companion to collisions with the host star.
56 of 100 outer-companion solutions are stable, and the stability strongly depends on the mutual inclination. Solutions with $i_{\rm mut}<60^\circ$ are often found to be stable, whereas polar configurations can excite planet b to high eccentricities and lead to collisions.
Figure~\ref{fig:ttv_pred} shows a subset of solutions that pass the \emph{N}-body stability tests. The global best-fit solution corresponds to a Jupiter-mass planet near the 13:1 commensurability ($\chi_{\rm TTV}^2 = 4.2$). The 13:1 and 6:1 solutions are statistically indistinguishable. The inner solutions have larger $\chi_{\rm TTV}^2$ but cannot be rejected.
Interestingly, several of the best-fit solutions predict a TTV turnover during \tess Cycle 9. The new timing constraints will help examine these solutions, although the properties of companion c are likely still to be degenerate if we do not have a direct detection of the companion.

\section{Discussion} \label{sec:discussion}

Arguably, three of the most intriguing patterns to emerge from stellar-obliquity studies of Jupiter-mass planets are that spin-orbit misalignments preferentially occur around hot stars \citep{Schlaufman10, Winn10}, are concentrated among close-in planets \citep{Rice22, Wang24, WangWang26}, and are found almost exclusively on circular orbits \citep{WangWangBatygin26, Espinoza25}.
\toib\ stands out as an apparent exception to all three trends.
It is a misaligned ($\lambda = 38.9^{+2.8}_{-2.7}\arcdeg$), Jupiter-mass planet ($M_p = 0.615^{+0.146}_{-0.155}\,M_{\rm Jup}$) on a highly eccentric orbit ($e = 0.524^{+0.064}_{-0.062}$) at $a \simeq 0.34$ au, around a star ($T_{\rm eff} = 6341^{+68}_{-70}$~K) cooler than the single-star obliquity transition near 6500~K.

The relatively large orbital separation of \toib\ is particularly important. Previous claims that single-star warm Jupiters are preferentially aligned were based largely on short-period warm Jupiters with orbital periods of $\sim10$ days \citep{Rice22, Wang24}.
Recent planet--planet scattering simulations provide a natural explanation for this trend: dynamically excited inner warm Jupiters with large orbital inclinations are preferentially driven to sufficiently high eccentricities that tidal migration removes them from the warm-Jupiter population, ultimately producing hot Jupiters \citep{Esposito26}. The surviving inner warm Jupiters are therefore biased toward eccentric but relatively well-aligned configurations.
At larger orbital separations, however, this removal becomes less efficient. Dynamically excited planets can retain both the high eccentricity and inclination without being removed from the warm-Jupiter population by tidal migration. 
This leads to the prediction that more distant warm Jupiters, particularly eccentric ones beyond $\sim0.3$ au, should exhibit a higher fraction of spin--orbit misalignment. \toib\ lies directly in this predicted regime.

An important caveat is that \toi has a candidate stellar companion at a projected separation of $\sim2360$ au. However, there is no obvious present-day mechanism through which a companion at this separation would alter the stellar rotation or spin--orbit geometry.
Recent empirical work, however, has found that the obliquity and rotation distributions of planet-hosting primaries in binary systems differ from those of apparently single stars, even when the stellar companions are widely separated \citep{WangWangOng26}. The physical origin of this binary dependence remains unclear.

Intriguingly, the architecture inferred from the TTV analysis broadly resembles the outcome of local Jupiter--Jupiter scattering. Although the TTV solutions are highly degenerate, combining the TTVs with the RV non-detection and dynamical-stability constraints leaves two viable classes of perturbers. An outer giant planet at $\sim1$--$2$ au is strongly favored, while an inner sub-Jovian near $\sim0.1$ au cannot be ruled out.
The favored outer companions have period ratios $P_c/P_b\sim4$--$15$, with the best solutions clustering near the 6:1 and 13:1 commensurabilities. The allowed outer companions span Neptune to super-Jupiter masses and eccentricities from nearly circular to $\sim0.7$. Their mutual inclinations are poorly constrained by the TTVs, but dynamical stability test strongly disfavors polar or retrograde configurations.
We note that the detection of TTV does not imply that the planet pair is in mean-motion resonance. It simply reflects that the period ratio of the pair is close enough to a ratio of integers to generate detectable TTVs. It is a detection bias as such configurations are more likely to generate TTVs large enough to detect.

This favored architecture, i.e., eccentric warm Jupiter accompanied by a surviving eccentric giant planet on a moderately separated and potentially mutually inclined orbit, is qualitatively consistent with the local-scattering simulations of \citet{Esposito26}. For warm Jupiters, these simulations typically produce surviving giant companions with eccentricities $e_c\sim0.1$--$0.6$, mutual inclinations $\lesssim30^\circ$, and orbital separations of $\sim5-10$ mutual Hill radii.

We note that while \toib provides strong evidence in support of local planet--planet scattering and follows the mass--eccentricity--inclination trend, scattering allow may not tell a complete picture of warm Jupiter dynamics. \kepler revealed a significant fraction of nearby transiting companions around warm Jupiters, and the survival of these planets suggests that such systems are unlikely to have experienced scattering. However, the \kepler result was based on only 27 systems, whereas \tess has increased the sample by nearly an order of magnitude. \tess may offer a new opportunity to assess the occurrence of transiting companions around warm Jupiters, of course after accounting for the limitations imposed by the observing baseline and gaps.

\tess will revisit \toi in Cycle 9 and is expected to capture two more transits of planet b. The new observations will likely help reduce the TTV degeneracy. Continued long-baseline RV monitoring will also be important for detecting companions or ruling out long-period, massive companions.

\begin{acknowledgments}
We thank the referee for helpful comments and Xian-Yu Wang and Daniel Yahalomi for insightful suggestions.

This research used the Delta advanced computing and data resource which is supported by the National Science Foundation (award OAC 2005572) and the State of Illinois. Delta is a joint effort of the University of Illinois Urbana-Champaign and its National Center for Supercomputing Applications.

S.W. was supported in part by the NASA Exoplanets Research Program NNH23ZDA001N-XRP (Grant No. 80NSSC24K0153), the NASA TESS General Investigator Program, Cycle 7, NNNH23ZDA001N-TESS (Grant No. 80NSSC25K7912), and the Heising-Simons Foundation (Grant No. 2023-4050). 
S.W. also acknowledges support through grant JWST-GO-09025.010-A, provided by NASA via the Space Telescope Science Institute under the JWST General Observers Program \#9025, and gratefully acknowledges support from the John and A-Lan Reynolds Faculty Research Fund.




The authors declare the use of generative AI in the research and writing process. According to the GAIDeT taxonomy (2025), the following tasks were delegated to GAI tools under full human supervision: Code generation, Code optimization, Data analysis, Visualization, Reproducibility testing, and Proofreading and editing.
The GAI tools used were: Anthropic Claude Opus 4.7, 4.8 and 5.5, OpenAI GPT-5.5. Opus 4.7, 4.8, and 5.5 were used to assist with generating figure and scripts based on users' existing transit, RV, and TTV analysis codes. GPT-5.5 was used to assist with grammar checking of the manuscript.
Responsibility for the final manuscript lies entirely with the authors.

\end{acknowledgments}

\begin{contribution}
JD conducted the formal analysis, wrote the manuscript, and managed its submission. SW led the NEID observations, contributed to the analysis and discussion, and helped write the manuscript. MR conducted the ground-based photometric observations and performed the data reduction.
\end{contribution}

\software{
\texttt{astropy} \citep{Astropy22}, 
\texttt{ArviZ} \citep{arviz:joss}, 
\texttt{celerite2} \citep{celerite2}, 
\texttt{exoplanet} \citep{exoplanet:joss}, 
\texttt{jaxoplanet} \citep{jaxoplanet:joss}, 
\texttt{jnkepler} \citep{jnkepler}, 
\texttt{PyMC} \citep{pymc2023}, 
\texttt{tinygp} \citep{tinygp}
}

\appendix

\section{Radial Velocities of TOI-1859}
We present the NEID RVs of \toi and their observing details in Table~\ref{tab:neid_rv_full}. These observations span three NEID eras (Eras 5, 6, and 7), each of which requires an independent RV offset in our modeling.

\restartappendixnumbering
\input{tables/rvs}

\section{Code Comparison}
\label{sec:code-comp}
We model the \toi system using {\tt exoplanet}, {\tt jaxoplanet}, and {\tt jnkepler} as an internal consistency and sanity check across different modeling frameworks.
The {\tt exoplanet} implementation is powered by {\tt PyTensor} and {\tt PyMC} and assumes purely Keplerian orbits. It is well suited for single-planet transit and RV modeling, as well as multiplanet systems with negligible dynamical interactions.
The {\tt jaxoplanet} package follows the overall design of {\tt exoplanet} but is instead powered by {\tt JAX} for tensor operations and {\tt NumPyro} for sampling.
The {\tt jnkepler} package is built on {\tt JAX} and {\tt NumPyro} and employs a differentiable $N$-body integrator based on a 4$^{\rm th}$-order Hermite scheme. It is well suited for modeling multiplanet systems with dynamical interactions for their TTV and RV signals.

\subsection{Single-Planet Transit Modeling}

We model the \tess transits of \toib independently using \texttt{exoplanet} and \texttt{jaxoplanet} for a direct comparison. 
The same model is adopted in both frameworks. Each transit is modeled separately with its own mid-transit time and Gaussian Process. Identical priors and sampling parameters (4 NUTS chains, each with 5000 tuning steps, 3000 posterior draws, and a target acceptance rate of 0.9) are used in both runs. The inferred posterior distributions are consistent between the two implementations, with parameter estimates agreeing well within $1\sigma$.

Despite the consistent inference results, we find that the sampling stage takes longer with \texttt{jaxoplanet}+\texttt{tinygp}. The full sampling run requires 200 minutes of wall-clock time on a Mac M1 Max chip, compared to 110 minutes for \texttt{exoplanet}+\texttt{celerite2}, about a factor of 2 difference. 
Based on our best assessment, a major contributing factor is the additional compilation and execution overhead. While our implementations are not necessarily fully optimized for each framework, we performed benchmarks to identify main sources of the computational differences.
Table~\ref{tab:benchmark} summarizes the results.
The forward light-curve computation is faster in \texttt{jaxoplanet}. However, because it does not use a precomputed analytic gradient, the gradient evaluation is slower by a factor of 3 compared to \texttt{exoplanet}. Moreover, the \texttt{celerite2} provides highly optimized forward and gradient calculations for the Gaussian Process, which are faster by a factor of 2--3 than the \texttt{tinygp}.

\restartappendixnumbering
\input{tables/benchmark}

\subsection{Single-Planet RV Modeling}
We model the RV observation independently using {\tt exoplanet} and {\tt jnkepler}.
We adopt a simple single-planet model, fixing the orbital period and the transit epoch, and stellar mass to their fiducial values.
Both models use identical priors, the same RV data set, and the same sampling configuration (4 NUTS chains, each with 5000 tuning steps, 3000 posterior draws, and a target acceptance rate of 0.8).
The two implementations yield statistically indistinguishable posteriors, demonstrating excellent agreement between {\tt exoplanet} and {\tt jnkepler}.
Both frameworks recover consistent constraints on the planet mass, eccentricity, and argument of periapsis.

\bibliography{toi1859}{}
\bibliographystyle{aasjournal}

\end{document}

%% file: tables/midts.tex
\begin{deluxetable}{cr@{$\,\pm\,$}lr@{$\,\pm\,$}l}
\tablecaption{Mid-transit times for \toib. \label{tabl:midts}}
\tablehead{
\colhead{Transit Num.} & 
\multicolumn{2}{c}{Mid-Transit Time} & 
\multicolumn{2}{c}{$O - C$} \\
\colhead{} & 
\multicolumn{2}{c}{(BJD$_{\rm TDB} - 2\,457\,000$)} &
\multicolumn{2}{c}{(minute)}
}
\startdata
1 & $1726.13954$ & $0.00095$ & $10.93$ & $1.36$ \\
3 & $1853.10766$ & $0.00091$ & $10.10$ & $1.31$ \\
4 & $1916.58940$ & $0.00109$ & $6.35$ & $1.57$ \\
12 & $2424.45583$ & $0.00098$ & $-5.66$ & $1.41$ \\
15 & $2614.90763$ & $0.00113$ & $-7.44$ & $1.63$ \\
17 & $2741.87286$ & $0.00103$ & $-12.42$ & $1.49$ \\
18 & $2805.35945$ & $0.00113$ & $-9.19$ & $1.62$ \\
19 & $2868.84210$ & $0.00097$ & $-11.63$ & $1.40$ \\
20 & $2932.32867$ & $0.00103$ & $-8.42$ & $1.48$ \\
26 & $3313.23860$ & $0.00121$ & $-2.88$ & $1.74$ \\
27 & $3376.72397$ & $0.00098$ & $-1.40$ & $1.41$ \\
28 & $3440.20872$ & $0.00099$ & $-0.81$ & $1.43$ \\
29 & $3503.69648$ & $0.00154$ & $4.10$ & $2.21$ \\
30 & $3567.17806$ & $0.00097$ & $0.12$ & $1.39$ \\
31 & $3630.66737$ & $0.00097$ & $7.27$ & $1.39$ \\
39 & $4138.55233$ & $0.00158$ & $21.94$ & $2.28$ \\
41 & $4265.52357$ & $0.00191$ & $25.61$ & $2.76$ \\
\hline
\multicolumn{5}{c}{Linear Ephemeris Fit} \\
\multicolumn{5}{c}{$T_0 = 1662.64761 \pm 0.00332$ (BJD$_{\rm TDB} - 2\,457\,000$)} \\
\multicolumn{5}{c}{$P = 63.48435 \pm 0.00015$ day} \\
\enddata
\tablecomments{The medians and standard deviations are reported from the transit fits. Linear ephemeris parameters are derived from the weighted least squares fit to all mid-transit times.}
\end{deluxetable}

%% file: tables/params.tex
\begin{deluxetable}{lll}
\tablecaption{System parameters for \toib. \label{tabl:params}}
\tablehead{
\colhead{Parameter} & 
\colhead{Description (unit)} & 
\colhead{Value}
}
\startdata
\multicolumn{3}{l}{Stellar parameters (adapted from \citealt{Dong23})} \\
$M_\star$ & Stellar mass ($M_\odot$) & $1.287 \pm 0.061$ \\
$\rho_\star$ & Stellar density (g\,cm$^{-3}$) & $0.73^{+0.21}_{-0.15}$ \\
$R_\star$ & Stellar radius ($R_\odot$) & $1.36^{+0.10}_{-0.12}$ \\
\hline
\multicolumn{3}{l}{Transit fit (assuming a circular orbit)} \\
$P$ & Orbital period (day) & $63.48435 \pm 0.00015$ \\
$T_0$ & Transit epoch (BJD$_{\rm TDB} - 2\,457\,000$) & $1662.64761 \pm 0.00332$ \\
$\rho_{\rm circ}$ & Circular-orbit stellar density (g\,cm$^{-3}$) & $3.156^{+0.385}_{-0.517}$ \\
$b$ & Impact parameter & $0.609^{+0.061}_{-0.047}$ \\
$R_p / R_\star$ & Planet-to-star radius ratio & $0.0700^{+0.0008}_{-0.0008}$ \\
\hline
\multicolumn{3}{l}{Joint transit + RV fit} \\
$M_p$ & Planet mass ($M_{\rm Jup}$) & $0.615^{+0.146}_{-0.155}$ \\
$e$ & Eccentricity & $0.524^{+0.064}_{-0.062}$ \\
$\omega$ & Argument of periapse ($^\circ$) & $45.0^{+13.3}_{-14.3}$ \\
$\sigma_{\rm jit}$ & RV jitter (m\,s$^{-1}$) & $0.87^{+1.03}_{-0.77}$ \\
$\gamma_{\rm era5}$ & NEID Era 5 offset (m\,s$^{-1}$) & $8.8^{+3.9}_{-4.1}$ \\
$\gamma_{\rm era6}$ & NEID Era 6 offset (m\,s$^{-1}$) & $-0.4^{+6.8}_{-7.2}$ \\
$\gamma_{\rm era7}$ & NEID Era 7 offset (m\,s$^{-1}$) & $14.0^{+4.8}_{-6.6}$ \\
\hline
\multicolumn{3}{l}{Derived parameters} \\
$R_p$ & Planet radius ($R_{\rm Jup}$) & $0.92^{+0.07}_{-0.08}$ \\
$a$ & Semi-major axis (au) & $0.3387^{+0.0056}_{-0.0051}$ \\
$a / R_\star$ & Planet-star separation & $54.0^{+4.0}_{-4.9}$ \\
$i$ & Orbital inclination ($^\circ$) & $88.79^{+0.25}_{-0.21}$ \\
\enddata
\tablecomments{We report the medians with 68\% highest-density intervals from the posterior distributions.}
\end{deluxetable}

%% file: tables/rvs.tex
\begin{deluxetable}{ccrrcccc}
\tablecaption{NEID radial velocities of \toi.\label{tab:neid_rv_full}}
\tablehead{
\colhead{UT date} &
\colhead{BJD$_{\rm TDB} - 2\,457\,000$} &
\colhead{RV} &
\colhead{$\sigma_{\rm RV}$} &
\colhead{Exp.\ time} &
\colhead{SNR} &
\colhead{Pipeline} &
\colhead{NEID era} \\
\colhead{} &
\colhead{} &
\colhead{(m s$^{-1}$)} &
\colhead{(m s$^{-1}$)} &
\colhead{(s)} &
\colhead{} &
\colhead{} &
\colhead{}
}
\startdata
2023-04-02 & 3036.94655 & 10.8 & 15.4 & 900 & 35 & \texttt{v1.5.3} & 5 \\
2023-04-02 & 3036.95646 & 16.3 & 17.2 & 900 & 31 & \texttt{v1.5.3} & 5 \\
2023-04-07 & 3041.88150 & 17.5 & 9.3 & 900 & 59 & \texttt{v1.5.3} & 5 \\
2023-04-07 & 3041.89215 & 3.6 & 9.4 & 900 & 59 & \texttt{v1.5.3} & 5 \\
2023-04-24 & 3058.90587 & 31.2 & 17.6 & 900 & 30 & \texttt{v1.5.3} & 5 \\
2023-04-24 & 3058.91640 & 25.6 & 17.2 & 900 & 30 & \texttt{v1.5.3} & 5 \\
2023-05-06 & 3070.93555 & $-$17.7 & 13.1 & 900 & 41 & \texttt{v1.5.2} & 5 \\
2023-05-06 & 3070.94622 & $-$10.2 & 12.6 & 900 & 43 & \texttt{v1.5.2} & 5 \\
2023-06-25 & 3120.92409 & 38.2 & 10.2 & 900 & 55 & \texttt{v1.5.2} & 5 \\
2023-06-25 & 3120.93481 & 30.8 & 10.5 & 900 & 53 & \texttt{v1.5.2} & 5 \\
2023-07-03 & 3128.65702 & $-$4.9 & 21.6 & 900 & 24 & \texttt{v1.5.2} & 5 \\
2023-07-03 & 3128.66924 & $-$3.7 & 24.9 & 900 & 20 & \texttt{v1.5.2} & 5 \\
2023-07-19 & 3144.96361 & $-$28.8 & 13.3 & 900 & 40 & \texttt{v1.5.2} & 5 \\
2025-02-01 & 3708.01424 & $-$28.2 & 23.2 & 1800 & 21 & \texttt{v1.5.2} & 6 \\
2025-02-26 & 3732.99499 & $-$5.5 & 6.4 & 1800 & 85 & \texttt{v1.5.2} & 6 \\
2026-02-24 & 4095.95124 & $-$6.2 & 6.2 & 1800 & 88 & \texttt{v1.5.2} & 7 \\
2026-02-26 & 4097.98700 & $-$14.5 & 7.5 & 1800 & 73 & \texttt{v1.5.2} & 7 \\
2026-03-01 & 4100.88709 & $-$4.5 & 9.2 & 1800 & 60 & \texttt{v1.5.3} & 7 \\
2026-03-04 & 4103.88484 & 8.0 & 9.8 & 1800 & 57 & \texttt{v1.5.3} & 7 \\
2026-03-07 & 4106.91162 & 34.5 & 21.9 & 1800 & 23 & \texttt{v1.5.3} & 7 \\
\enddata
\tablecomments{We adopt the order-weighted CCF RVs (\texttt{ccfrvmod}) and uncertainties (\texttt{dvrms}), subtracting the median RV of $-21070.85$ m\,s$^{-1}$. Pipeline denotes the \texttt{NEID-DRP} version used for data reduction. The observations span three NEID eras (5, 6, 7) from 2023 to 2026; the independently fitted era-specific RV offsets are not subtracted here.}
\end{deluxetable}

%% file: tables/benchmark.tex
\begin{deluxetable}{lccc}
\tablecaption{Benchmark timing comparison between \texttt{exoplanet}+\texttt{celerite2} and \texttt{jaxoplanet}+\texttt{tinygp}.\label{tab:benchmark}}
\tablehead{
\colhead{Implementation} &
\colhead{\texttt{exoplanet}+\texttt{celerite2}} &
\colhead{\texttt{jaxoplanet}+\texttt{tinygp}} &
\colhead{Speedup} \\
&
\colhead{(ms)} &
\colhead{(ms)} &
}
\startdata
Light-curve model (forward; 5600 data points)                     & 0.21 & 0.19 & 1.1 \\
Light-curve model (gradient; 5600 data points)                    & 0.32 & 1.0  & 0.31 \\
Gaussian-process model (forward; 14 segments$\times$400 points)   & 0.51 & 1.0  & 0.50 \\
Gaussian-process model (gradient; 14 segments$\times$400 points)  & 1.4  & 4.8  & 0.28 \\
Full LC+GP model (forward + gradient)                             & 3.0  & 7.6  & 0.39 \\
\enddata
\tablecomments{Speedup is defined as the runtime ratio $t_{\tt exoplanet+celerite2} / t_{\tt jaxoplanet+tinygp}$. Timings are wall-clock runtimes measured on a Mac M1 Max using CPU-only execution. The benchmark configuration is comparable to the number of observations for \toib , with 14 transits, each containing about 400 data points.}
\end{deluxetable}

%% file: toi1859.bib
@ARTICLE{Brahm25,
       author = {{Brahm}, Rafael and {Trifonov}, Trifon and {Jord{\'a}n}, Andr{\'e}s and {Henning}, Thomas and {Espinoza}, N{\'e}stor and {Rojas}, Felipe I. and {Tala Pinto}, Marcelo and {Jones}, Mat{\'\i}as I. and {Thorngren}, Daniel and {Acu{\~n}a}, Lorena and et al.},
        title = "{A Compact Multiplanet System of Three Transiting Giant Planets around TIC 118798035}",
      journal = {\apjl},
         year = 2025,
        month = dec,
       volume = {995},
       number = {2},
          eid = {L43},
        pages = {L43},
          doi = {10.3847/2041-8213/ae2603},
archivePrefix = {arXiv},
       eprint = {2510.19162},
 primaryClass = {astro-ph.EP},
       adsurl = {https://scixplorer.org/abs/2025ApJ...995L..43B}
}

@ARTICLE{Bozhilov23,
       author = {{Bozhilov}, Vladimir and {Antonova}, Desislava and {Hobson}, Melissa J. and {Brahm}, Rafael and {Jord{\'a}n}, Andr{\'e}s and {Henning}, Thomas and {Eberhardt}, Jan and {Rojas}, Felipe I. and {Batygin}, Konstantin and {Torres-Miranda}, Pascal and et al.},
        title = "{A 2:1 Mean-motion Resonance Super-Jovian Pair Revealed by TESS, FEROS, and HARPS}",
      journal = {\apjl},
         year = 2023,
        month = apr,
       volume = {946},
       number = {2},
          eid = {L36},
        pages = {L36},
          doi = {10.3847/2041-8213/acbd4f},
archivePrefix = {arXiv},
       eprint = {2302.10838},
 primaryClass = {astro-ph.EP},
       adsurl = {https://scixplorer.org/abs/2023ApJ...946L..36B}
}

@ARTICLE{Mihaylov26,
       author = {{Mihaylov}, Deyan P. and {Eberhardt}, Jan and {Trifonov}, Trifon and {Brahm}, Rafael and {Henning}, Thomas and {Jord{\'a}n}, Andr{\'e}s and {Stoeva}, Denitza and {Jones}, Mat{\'\i}as I. and {Acu{\~n}a-Aguirre}, Lorena and {Stefanov}, Stefan and et al.},
        title = "{A Warm Massive Pair of Planets around TOI-1232 Revealed with Transit-timing Variations and Doppler Spectroscopy}",
      journal = {\aj},
         year = 2026,
        month = mar,
       volume = {171},
       number = {3},
          eid = {173},
        pages = {173},
          doi = {10.3847/1538-3881/ae2312},
archivePrefix = {arXiv},
       eprint = {2603.18395},
 primaryClass = {astro-ph.EP},
       adsurl = {https://scixplorer.org/abs/2026AJ....171..173M}
}

@ARTICLE{Eberhardt25,
       author = {{Eberhardt}, Jan and {Trifonov}, Trifon and {Henning}, Thomas and {Tala Pinto}, Marcelo and {Brahm}, Rafael and {Jord{\'a}n}, Andr{\'e}s and {Espinoza}, Nestor and {Jones}, Mat{\'\i}as I. and {Hobson}, Melissa J. and {Rojas}, Felipe I. and et al.},
        title = "{TOI-6695: A Pair of Near-resonant Massive Planets Observed with TESS from the WINE Survey}",
      journal = {\aj},
         year = 2025,
        month = jun,
       volume = {169},
       number = {6},
          eid = {298},
        pages = {298},
          doi = {10.3847/1538-3881/adc44e},
       adsurl = {https://scixplorer.org/abs/2025AJ....169..298E}
}

@ARTICLE{Mireles26,
       author = {{Mireles}, Ismael and {Ulmer-Moll}, Sol{\`e}ne and {Liveoak}, Donald and {Dragomir}, Diana and {Korth}, Judith and {Venner}, Alexander and {Collins}, Karen A. and {Triaud}, Amaury H.~M.~J. and {Guillot}, Tristan and {Petit}, Antoine and et al.},
        title = "{Uncovering the rapidly evolving orbits of the dynamic TOI-201 system}",
      journal = {Science Advances},
         year = 2026,
        month = apr,
       volume = {12},
        pages = {6.2618},
          doi = {10.1126/sciadv.aef2618},
archivePrefix = {arXiv},
       eprint = {2604.23929},
 primaryClass = {astro-ph.EP},
       adsurl = {https://scixplorer.org/abs/2026SciA...12f2618M}
}

@ARTICLE{Maciejewski25,
       author = {{Maciejewski}, Gracjan and {{\L}oboda}, Weronika},
        title = "{A Transiting Giant on a 7.7 yr Orbit Revealed by Transit Timing Variations in the TOI-201 System}",
      journal = {\apjl},
         year = 2025,
        month = aug,
       volume = {988},
       number = {2},
          eid = {L63},
        pages = {L63},
          doi = {10.3847/2041-8213/adefe5},
archivePrefix = {arXiv},
       eprint = {2507.11504},
 primaryClass = {astro-ph.EP},
       adsurl = {https://scixplorer.org/abs/2025ApJ...988L..63M}
}

@ARTICLE{Bryan16,
       author = {{Bryan}, Marta L. and {Knutson}, Heather A. and {Howard}, Andrew W. and {Ngo}, Henry and {Batygin}, Konstantin and {Crepp}, Justin R. and {Fulton}, B.~J. and {Hinkley}, Sasha and {Isaacson}, Howard and {Johnson}, John A. and et al.},
        title = "{Statistics of Long Period Gas Giant Planets in Known Planetary Systems}",
      journal = {\apj},
         year = 2016,
        month = apr,
       volume = {821},
       number = {2},
          eid = {89},
        pages = {89},
          doi = {10.3847/0004-637X/821/2/89},
archivePrefix = {arXiv},
       eprint = {1601.07595},
 primaryClass = {astro-ph.EP},
       adsurl = {https://ui.adsabs.harvard.edu/abs/2016ApJ...821...89B}
}

@ARTICLE{Kozai62,
       author = {{Kozai}, Yoshihide},
        title = "{Secular perturbations of asteroids with high inclination and eccentricity}",
      journal = {\aj},
         year = 1962,
        month = nov,
       volume = {67},
        pages = {591-598},
          doi = {10.1086/108790},
       adsurl = {https://ui.adsabs.harvard.edu/abs/1962AJ.....67..591K}
}

@ARTICLE{Lidov62,
       author = {{Lidov}, M.~L.},
        title = "{The evolution of orbits of artificial satellites of planets under the action of gravitational perturbations of external bodies}",
      journal = {\planss},
         year = 1962,
        month = oct,
       volume = {9},
       number = {10},
        pages = {719-759},
          doi = {10.1016/0032-0633(62)90129-0},
       adsurl = {https://ui.adsabs.harvard.edu/abs/1962P&SS....9..719L}
}

@ARTICLE{vonZeipel10,
       author = {{von Zeipel}, H.},
        title = "{Sur l'application des s{\'e}ries de M. Lindstedt {\`a} l'{\'e}tude du mouvement des com{\`e}tes p{\'e}riodiques}",
      journal = {Astronomische Nachrichten},
         year = 1910,
        month = mar,
       volume = {183},
       number = {22},
        pages = {345},
          doi = {10.1002/asna.19091832202},
       adsurl = {https://ui.adsabs.harvard.edu/abs/1910AN....183..345V}
}

@ARTICLE{Rein12,
       author = {{Rein}, H. and {Liu}, S.-F.},
        title = "{REBOUND: an open-source multi-purpose N-body code for collisional dynamics}",
      journal = {\aap},
         year = 2012,
        month = jan,
       volume = {537},
          eid = {A128},
        pages = {A128},
          doi = {10.1051/0004-6361/201118085},
archivePrefix = {arXiv},
       eprint = {1110.4876},
 primaryClass = {astro-ph.EP},
       adsurl = {https://ui.adsabs.harvard.edu/abs/2012A&A...537A.128R}
}

@article{Rein15,
  title={{IAS15}: a fast, adaptive, high-order integrator for gravitational dynamics, accurate to machine precision over a billion orbits},
  author={Rein, Hanno and Spiegel, David S},
  journal={Monthly Notices of the Royal Astronomical Society},
  volume={446},
  number={2},
  pages={1424--1437},
  year={2015},
  publisher={Oxford University Press}
}

@ARTICLE{Veras11,
       author = {{Veras}, Dimitri and {Ford}, Eric B. and {Payne}, Matthew J.},
        title = "{Quantifying the Challenges of Detecting Unseen Planetary Companions with Transit Timing Variations}",
      journal = {\apj},
         year = 2011,
        month = feb,
       volume = {727},
       number = {2},
          eid = {74},
        pages = {74},
          doi = {10.1088/0004-637X/727/2/74},
archivePrefix = {arXiv},
       eprint = {1011.1466},
 primaryClass = {astro-ph.EP},
       adsurl = {https://ui.adsabs.harvard.edu/abs/2011ApJ...727...74V}
}

@ARTICLE{Yahalomi26,
       author = {{Yahalomi}, Daniel A. and {Kipping}, David},
        title = "{Mapping the Orbital Landscape of Perturbing Planet Solutions for Single-planet Systems with TTVs}",
      journal = {\apj},
         year = 2026,
        month = feb,
       volume = {998},
       number = {1},
          eid = {136},
        pages = {136},
          doi = {10.3847/1538-4357/ae313d},
archivePrefix = {arXiv},
       eprint = {2411.10493},
 primaryClass = {astro-ph.EP},
       adsurl = {https://ui.adsabs.harvard.edu/abs/2026ApJ...998..136Y}
}

@ARTICLE{Naoz16,
       author = {{Naoz}, Smadar},
        title = "{The Eccentric Kozai-Lidov Effect and Its Applications}",
      journal = {\araa},
         year = 2016,
        month = sep,
       volume = {54},
        pages = {441-489},
          doi = {10.1146/annurev-astro-081915-023315},
archivePrefix = {arXiv},
       eprint = {1601.07175},
 primaryClass = {astro-ph.EP},
       adsurl = {https://ui.adsabs.harvard.edu/abs/2016ARA&A..54..441N}
}

@ARTICLE{Petrovich15,
       author = {{Petrovich}, Cristobal},
        title = "{The Stability and Fates of Hierarchical Two-planet Systems}",
      journal = {\apj},
         year = 2015,
        month = aug,
       volume = {808},
       number = {2},
          eid = {120},
        pages = {120},
          doi = {10.1088/0004-637X/808/2/120},
archivePrefix = {arXiv},
       eprint = {1506.05464},
 primaryClass = {astro-ph.EP},
       adsurl = {https://ui.adsabs.harvard.edu/abs/2015ApJ...808..120P}
}

@article{Trifonov21,
  author        = {{Trifonov}, Trifon and {Brahm}, Rafael and {Espinoza}, Nestor and others},
  title         = {{A Pair of Warm Giant Planets near the 2:1 Mean Motion Resonance around the K-dwarf Star TOI-2202}},
  journal       = {\aj},
  year          = {2021},
  volume        = {162},
  number        = {6},
  eid           = {283},
  pages         = {283},
  doi           = {10.3847/1538-3881/ac1bbe},
  archivePrefix = {arXiv},
  eprint        = {2108.05323},
  primaryClass  = {astro-ph.EP}
}

@article{Trifonov23,
  author        = {{Trifonov}, Trifon and {Brahm}, Rafael and {Jordán}, Andrés and others},
  title         = {{TOI-2525 b and c: A Pair of Massive Warm Giant Planets with Strong Transit Timing Variations Revealed by TESS}},
  journal       = {\aj},
  year          = {2023},
  volume        = {165},
  number        = {4},
  eid           = {179},
  pages         = {179},
  doi           = {10.3847/1538-3881/acba9b},
  archivePrefix = {arXiv},
  eprint        = {2302.05694},
  primaryClass  = {astro-ph.EP}
}

@article{Hobson23,
  author        = {{Hobson}, Melissa J. and {Trifonov}, Trifon and {Henning}, Thomas and others},
  title         = {{TOI-199 b: A Well-characterized 100 day Transiting Warm Giant Planet with TTVs Seen from Antarctica}},
  journal       = {\aj},
  year          = {2023},
  volume        = {166},
  number        = {5},
  eid           = {201},
  pages         = {201},
  doi           = {10.3847/1538-3881/acfc1d},
  archivePrefix = {arXiv},
  eprint        = {2309.14915},
  primaryClass  = {astro-ph.EP}
}

@article{Vitkova25,
  author        = {{V{\'i}tkov{\'a}}, Michaela and {Brahm}, Rafael and {Trifonov}, Trifon and others},
  title         = {{TOI-4504: Exceptionally Large Transit Timing Variations Induced by Two Resonant Warm Gas Giants in a Three-planet System}},
  journal       = {\apjl},
  year          = {2025},
  volume        = {978},
  number        = {2},
  eid           = {L22},
  pages         = {L22},
  doi           = {10.3847/2041-8213/ad9a53},
  archivePrefix = {arXiv},
  eprint        = {2412.05609},
  primaryClass  = {astro-ph.EP}
}

@ARTICLE{Alqasim25,
       author = {{Alqasim}, Ahlam and {Hirano}, Teruyuki and {Hori}, Yasunori and {Kawata}, Daisuke and {Livingston}, John and {Howell}, Steve B. and {Lanza}, Antonino F. and {Mann}, Andrew W. and {Ziegler}, Carl and {Brice{\~n}o}, C{\'e}sar and {Beichman}, Charles A. and {Ciardi}, David R. and {Strakhov}, Ivan A. and {Lund}, Michael B. and {Law}, Nicholas},
        title = "{Investigating the eccentricity distribution of transiting, long-period giant planets}",
      journal = {\mnras},
         year = 2025,
        month = may,
       volume = {539},
       number = {1},
        pages = {307-329},
          doi = {10.1093/mnras/staf418},
archivePrefix = {arXiv},
       eprint = {2504.05480},
 primaryClass = {astro-ph.EP},
       adsurl = {https://ui.adsabs.harvard.edu/abs/2025MNRAS.539..307A}
}

@software{jnkepler,
       author = {{Masuda}, Kento},
        title = "{jnkepler: Differentiable N-body model for multi-planet systems}",
 howpublished = {Astrophysics Source Code Library, record ascl:2505.006},
         year = 2025,
        month = may,
          eid = {ascl:2505.006},
archivePrefix = {ascl},
       eprint = {2505.006},
       adsurl = {https://ui.adsabs.harvard.edu/abs/2025ascl.soft05006M}
}

@ARTICLE{Morgan25,
       author = {{Morgan}, Marvin and {Bowler}, Brendan P. and {Tran}, Quang H. and {Wittenmyer}, Robert A. and {Wright}, Duncan J. and {Zhou}, George and {Fairnington}, Tyler R.},
        title = "{Exploring Warm Jupiter Migration Pathways with Eccentricities. I. Catalog of Uniform Keplerian Fits to Radial Velocities of 200 Warm Jupiters}",
      journal = {\apjs},
         year = 2025,
        month = oct,
       volume = {280},
       number = {2},
          eid = {76},
        pages = {76},
          doi = {10.3847/1538-4365/adf55d},
archivePrefix = {arXiv},
       eprint = {2510.02564},
 primaryClass = {astro-ph.EP},
       adsurl = {https://ui.adsabs.harvard.edu/abs/2025ApJS..280...76M}
}

@ARTICLE{Morgan26,
       author = {{Morgan}, Marvin and {Bowler}, Brendan P. and {Tran}, Quang H.},
        title = "{Exploring Warm Jupiter Migration Pathways with Eccentricities. II. Correlations with Host Star Properties and Orbital Separation}",
      journal = {\aj},
         year = 2026,
        month = jan,
       volume = {171},
       number = {1},
          eid = {19},
        pages = {19},
          doi = {10.3847/1538-3881/ae0e16},
archivePrefix = {arXiv},
       eprint = {2510.02591},
 primaryClass = {astro-ph.EP},
       adsurl = {https://ui.adsabs.harvard.edu/abs/2026AJ....171...19M}
}

@article{Zhu22,
  author = {Zhu, Wei},
  title = {The Intrinsic Multiplicity Distribution of Exoplanets Revealed from the Radial Velocity Method},
  journal = {The Astronomical Journal},
  volume = {164},
  number = {1},
  pages = {5},
  year = {2022},
  doi = {10.3847/1538-3881/ac6f59},
  archivePrefix = {arXiv},
  eprint = {2201.03782},
  primaryClass = {astro-ph.EP}
}

@article{Li26,
  author = {Li, Jiayin and Zhu, Wei},
  title = {The Intrinsic Multiplicity Distribution of Exoplanets Revealed from the Radial Velocity Method. II. Constraints on Giant Planet Multiplicity from Different Surveys},
  journal = {arXiv e-prints},
  eid = {arXiv:2603.01534},
  year = {2026},
  archivePrefix = {arXiv},
  eprint = {2603.01534},
  primaryClass = {astro-ph.EP},
  doi = {10.48550/arXiv.2603.01534}
}

@ARTICLE{Huang16,
       author = {{Huang}, Chelsea and {Wu}, Yanqin and {Triaud}, Amaury H.~M.~J.},
        title = "{Warm Jupiters Are Less Lonely than Hot Jupiters: Close Neighbors}",
      journal = {\apj},
         year = 2016,
        month = jul,
       volume = {825},
       number = {2},
          eid = {98},
        pages = {98},
          doi = {10.3847/0004-637X/825/2/98},
archivePrefix = {arXiv},
       eprint = {1601.05095},
 primaryClass = {astro-ph.EP},
       adsurl = {https://ui.adsabs.harvard.edu/abs/2016ApJ...825...98H}
}

@ARTICLE{Wu23,
       author = {{Wu}, Dong-Hong and {Rice}, Malena and {Wang}, Songhu},
        title = "{Evidence for Hidden Nearby Companions to Hot Jupiters}",
      journal = {\aj},
         year = 2023,
        month = apr,
       volume = {165},
       number = {4},
          eid = {171},
        pages = {171},
          doi = {10.3847/1538-3881/acbf3f},
archivePrefix = {arXiv},
       eprint = {2302.12778},
 primaryClass = {astro-ph.EP},
       adsurl = {https://ui.adsabs.harvard.edu/abs/2023AJ....165..171W}
}

@ARTICLE{Dong26,
       author = {{Dong}, Jiayin and {Lee}, Eve J. and {Kokubo}, Eiichiro and {Murray-Clay}, Ruth and {Gupta}, Arvind and {Turner}, Gavin},
        title = "{Planet─Planet Scattering Explains the Mass─Eccentricity Relation of Warm Jupiters}",
      journal = {\apjl},
         year = 2026,
        month = aug,
       volume = {1007},
       number = {2},
          eid = {L29},
        pages = {L29},
          doi = {10.3847/2041-8213/ae930e},
archivePrefix = {arXiv},
       eprint = {2603.22426},
 primaryClass = {astro-ph.EP},
       adsurl = {https://ui.adsabs.harvard.edu/abs/2026ApJ..1007L..29D}
}

@ARTICLE{Anderson20,
       author = {{Anderson}, Kassandra R. and {Lai}, Dong and {Pu}, Bonan},
        title = "{In situ scattering of warm Jupiters and implications for dynamical histories}",
      journal = {\mnras},
         year = 2020,
        month = jan,
       volume = {491},
       number = {1},
        pages = {1369-1383},
          doi = {10.1093/mnras/stz3119},
archivePrefix = {arXiv},
       eprint = {1908.04300},
 primaryClass = {astro-ph.EP},
       adsurl = {https://ui.adsabs.harvard.edu/abs/2020MNRAS.491.1369A}
}

@ARTICLE{Dawson13,
       author = {{Dawson}, Rebekah I. and {Murray-Clay}, Ruth A.},
        title = "{Giant Planets Orbiting Metal-rich Stars Show Signatures of Planet-Planet Interactions}",
      journal = {\apjl},
         year = 2013,
        month = apr,
       volume = {767},
       number = {2},
          eid = {L24},
        pages = {L24},
          doi = {10.1088/2041-8205/767/2/L24},
archivePrefix = {arXiv},
       eprint = {1302.6244},
 primaryClass = {astro-ph.EP},
       adsurl = {https://ui.adsabs.harvard.edu/abs/2013ApJ...767L..24D}
}

@ARTICLE{Dawson20,
       author = {{Dawson}, Rebekah I.},
        title = "{Robustly Detecting Changes in Warm Jupiters' Transit Impact Parameters}",
      journal = {\aj},
         year = 2020,
        month = may,
       volume = {159},
       number = {5},
          eid = {223},
        pages = {223},
          doi = {10.3847/1538-3881/ab7fa5},
archivePrefix = {arXiv},
       eprint = {2003.13796},
 primaryClass = {astro-ph.EP},
       adsurl = {https://ui.adsabs.harvard.edu/abs/2020AJ....159..223D}
}

@ARTICLE{Gupta24,
       author = {{Gupta}, Arvind F. and {Millholland}, Sarah C. and {Im}, Haedam and {Dong}, Jiayin and {Jackson}, Jonathan M. and {Carleo}, Ilaria and {Libby-Roberts}, Jessica and {Delamer}, Megan and {Giovinazzi}, Mark R. and {Lin}, Andrea S.~J. and {Kanodia}, Shubham and {Wang}, Xian-Yu and {Stassun}, Keivan and {Masseron}, Thomas and {Dragomir}, Diana and {Mahadevan}, Suvrath and {Wright}, Jason and {Alvarado-Montes}, Jaime A. and {Bender}, Chad and {Blake}, Cullen H. and {Caldwell}, Douglas and {Ca{\~n}as}, Caleb I. and {Cochran}, William D. and {Dalba}, Paul and {Everett}, Mark E. and {Fernandez}, Pipa and {Golub}, Eli and {Guillet}, Bruno and {Halverson}, Samuel and {Hebb}, Leslie and {Higuera}, Jesus and {Huang}, Chelsea X. and {Klusmeyer}, Jessica and {Knight}, Rachel and {Leroux}, Liouba and {Logsdon}, Sarah E. and {Loose}, Margaret and {McElwain}, Michael W. and {Monson}, Andrew and {Ninan}, Joe P. and {Nowak}, Grzegorz and {Palle}, Enric and {Patel}, Yatrik and {Pepper}, Joshua and {Primm}, Michael and {Rajagopal}, Jayadev and {Robertson}, Paul and {Roy}, Arpita and {Schneider}, Donald P. and {Schwab}, Christian and {Schweiker}, Heidi and {Sgro}, Lauren and {Shimizu}, Masao and {Simard}, Georges and {Stef{\'a}nsson}, Gudmundur and {Stevens}, Daniel J. and {Villanueva}, Steven and {Wisniewski}, John and {Will}, Stefan and {Ziegler}, Carl},
        title = "{A hot-Jupiter progenitor on a super-eccentric retrograde orbit}",
      journal = {\nat},
         year = 2024,
        month = aug,
       volume = {632},
       number = {8023},
        pages = {50-54},
          doi = {10.1038/s41586-024-07688-3},
       adsurl = {https://ui.adsabs.harvard.edu/abs/2024Natur.632...50G}
}

@ARTICLE{Dong23,
       author = {{Dong}, Jiayin and {Wang}, Songhu and {Rice}, Malena and {Zhou}, George and {Huang}, Chelsea X. and {Dawson}, Rebekah I. and {Stef{\'a}nsson}, Gudmundur K. and {Halverson}, Samuel and {Kanodia}, Shubham and {Mahadevan}, Suvrath and {McElwain}, Michael W. and {Alvarado-Montes}, Jaime A. and {Ninan}, Joe P. and {Robertson}, Paul and {Roy}, Arpita and {Schwab}, Christian and {Logsdon}, Sarah E. and {Terrien}, Ryan C. and {Collins}, Karen A. and {Srdoc}, Gregor and {Sefako}, Ramotholo and {Laloum}, Didier and {Latham}, David W. and {Bieryla}, Allyson and {Dalba}, Paul A. and {Dragomir}, Diana and {Villanueva}, Steven and {Howell}, Steve B. and {Ricker}, George R. and {Seager}, S. and {Winn}, Joshua N. and {Jenkins}, Jon M. and {Shporer}, Avi and {Rapetti}, David},
        title = "{TOI-1859b: A 64 Day Warm Jupiter on an Eccentric and Misaligned Orbit}",
      journal = {\apjl},
         year = 2023,
        month = jul,
       volume = {951},
       number = {2},
          eid = {L29},
        pages = {L29},
          doi = {10.3847/2041-8213/acd93d},
archivePrefix = {arXiv},
       eprint = {2305.16495},
 primaryClass = {astro-ph.EP},
       adsurl = {https://ui.adsabs.harvard.edu/abs/2023ApJ...951L..29D}
}

@ARTICLE{Naponiello26,
       author = {{Naponiello}, Luca},
        title = "{A homogeneous transit-timing-variation investigation of all TESS systems with a confirmed single-transiting planet}",
      journal = {\aap},
         year = 2026,
        month = jan,
       volume = {705},
          eid = {A5},
        pages = {A5},
          doi = {10.1051/0004-6361/202557512},
archivePrefix = {arXiv},
       eprint = {2511.16504},
 primaryClass = {astro-ph.EP},
       adsurl = {https://ui.adsabs.harvard.edu/abs/2026A&A...705A...5N}
}

@mastersthesis{Jull25,
  author       = {Abilene Jull},
  title        = {Detecting Transit Time Variations in Exoplanets using TESS Data},
  school       = {University of British Columbia},
  year         = {2025},
  type         = {Undergraduate Thesis},
  url          = {https://open.library.ubc.ca/media/download/pdf/52966/1.0449033/6},
  note         = {Accessed 2026-05-25}
}

@INPROCEEDINGS{Jenkins16,
   author = {{Jenkins}, J.~M. and {Twicken}, J.~D. and {McCauliff}, S. and 
	{Campbell}, J. and {Sanderfer}, D. and {Lung}, D. and {Mansouri-Samani}, M. and 
	{Girouard}, F. and {Tenenbaum}, P. and {Klaus}, T. and {Smith}, J.~C. and 
	{Caldwell}, D.~A. and {Chacon}, A.~D. and {Henze}, C. and {Heiges}, C. and 
	{Latham}, D.~W. and {Morgan}, E. and {Swade}, D. and {Rinehart}, S. and 
	{Vanderspek}, R.},
    title = "{The TESS science processing operations center}",
booktitle = {Software and Cyberinfrastructure for Astronomy IV},
     year = 2016,
   series = {\procspie},
   volume = 9913,
    month = aug,
      eid = {99133E},
    pages = {99133E},
      doi = {10.1117/12.2233418},
   adsurl = {http://adsabs.harvard.edu/abs/2016SPIE.9913E..3EJ}
}

@ARTICLE{Huang20a,
       author = {{Huang}, Chelsea X. and {Vanderburg}, Andrew and {P{\'a}l}, Andras and {Sha}, Lizhou and {Yu}, Liang and {Fong}, Willie and {Fausnaugh}, Michael and {Shporer}, Avi and {Guerrero}, Natalia and {Vanderspek}, Roland and {Ricker}, George},
        title = "{Photometry of 10 Million Stars from the First Two Years of TESS Full Frame Images: Part I}",
      journal = {Research Notes of the American Astronomical Society},
         year = 2020,
        month = nov,
       volume = {4},
       number = {11},
          eid = {204},
        pages = {204},
          doi = {10.3847/2515-5172/abca2e},
archivePrefix = {arXiv},
       eprint = {2011.06459},
 primaryClass = {astro-ph.EP},
       adsurl = {https://ui.adsabs.harvard.edu/abs/2020RNAAS...4..204H}
}

@ARTICLE{Huang20b,
       author = {{Huang}, Chelsea X. and {Vanderburg}, Andrew and {P{\'a}l}, Andras and {Sha}, Lizhou and {Yu}, Liang and {Fong}, Willie and {Fausnaugh}, Michael and {Shporer}, Avi and {Guerrero}, Natalia and {Vanderspek}, Roland and {Ricker}, George},
        title = "{Photometry of 10 Million Stars from the First Two Years of TESS Full Frame Images: Part II}",
      journal = {Research Notes of the American Astronomical Society},
         year = 2020,
        month = nov,
       volume = {4},
       number = {11},
          eid = {206},
        pages = {206},
          doi = {10.3847/2515-5172/abca2d},
       adsurl = {https://ui.adsabs.harvard.edu/abs/2020RNAAS...4..206H}
}

@article{Dawson12,
    author = {{Dawson}, Rebekah I. and {Johnson}, John Asher},
    title = "{The Photoeccentric Effect and Proto-Hot Jupiters. I. Measuring Photometric Eccentricities of Individual Transiting Planets}",
    journal = {\apj},
    year = 2012,
    volume = {756},
    number = {2},
    pages = {122},
    doi = {10.1088/0004-637X/756/2/122}
}

@ARTICLE{Kipping13,
   author = {{Kipping}, D.~M.},
    title = "{Efficient, uninformative sampling of limb darkening coefficients
              for two-parameter laws}",
  journal = {\mnras},
     year = 2013,
    month = nov,
   volume = 435,
    pages = {2152-2160},
      doi = {10.1093/mnras/stt1435},
   adsurl = {http://adsabs.harvard.edu/abs/2013MNRAS.435.2152K}
}

@ARTICLE{exoplanet:joss,
       author = {{Foreman-Mackey}, Daniel and {Luger}, Rodrigo and {Agol}, Eric and {Barclay}, Thomas and {Bouma}, Luke G. and {Brandt}, Timothy D. and {Czekala}, Ian and {David}, Trevor J. and {Dong}, Jiayin and {Gilbert}, Emily A. and {Gordon}, Tyler A. and {Hedges}, Christina and {Hey}, Daniel R. and {Morris}, Brett M. and {Price-Whelan}, Adrian M. and {Savel}, Arjun B.},
        title = "{exoplanet: Gradient-based probabilistic inference for exoplanet data \& other astronomical time series}",
      journal = {arXiv e-prints},
         year = 2021,
        month = may,
          eid = {arXiv:2105.01994},
        pages = {arXiv:2105.01994},
archivePrefix = {arXiv},
       eprint = {2105.01994},
 primaryClass = {astro-ph.IM},
       adsurl = {https://ui.adsabs.harvard.edu/abs/2021arXiv210501994F}
}

@software{jaxoplanet:joss,
       author = {{Hattori}, Soichiro and {Garcia}, Lionel and {Murray}, Catriona and {Dong}, Jiayin and {Dholakia}, Shashank and {Degen}, David and {Foreman-Mackey}, Daniel},
        title = "{exoplanet-dev/jaxoplanet: Astronomical time series analysis with JAX}",
         year = 2025,
        month = may,
          eid = {10.5281/zenodo.10736936},
          doi = {10.5281/zenodo.10736936},
      version = {v0.1.0},
    publisher = {Zenodo},
       adsurl = {https://ui.adsabs.harvard.edu/abs/2024zndo..10736936H}
}

@article{pymc2023,
  title = {{PyMC}: A Modern and Comprehensive Probabilistic Programming Framework in {P}ython},
  author = {Oriol Abril-Pla and Virgile Andreani and Colin Carroll and Larry Dong and Christopher J. Fonnesbeck and Maxim Kochurov and Ravin Kumar and Junpeng Lao and Christian C. Luhmann and Osvaldo A. Martin and Michael Osthege and Ricardo Vieira and Thomas Wiecki and Robert Zinkov },
  journal = {{PeerJ} Computer Science},
  volume = {9},
  number = {e1516},
  doi = {10.7717/peerj-cs.1516},
  year = {2023}
}

@article{arviz:joss,
doi = {10.21105/joss.09889},
url = {https://doi.org/10.21105/joss.09889},
year = {2026},
publisher = {The Open Journal},
volume = {11},
number = {119},
pages = {9889},
author = {Martin, Osvaldo A. and Abril-Pla, Oriol and Deklerk, Jordan and Axen, Seth D. and Carroll, Colin and Hartikainen, Ari and Vehtari, Aki},
title = {ArviZ: a modular and flexible library for exploratory analysis of Bayesian models},
journal = {Journal of Open Source Software}}

@article{celerite2,
   author = {{Foreman-Mackey}, D.},
    title = "{Scalable Backpropagation for Gaussian Processes using Celerite}",
  journal = {Research Notes of the American Astronomical Society},
     year = 2018,
    month = feb,
   volume = 2,
   number = 1,
    pages = {31},
      doi = {10.3847/2515-5172/aaaf6c},
   adsurl = {http://adsabs.harvard.edu/abs/2018RNAAS...2a..31F}
}

@article{VanderPlas15,
    author = {{VanderPlas}, Jacob T. and {Ivezi{\'c}}, {\v{Z}}eljko},
    title = "{Periodograms for Multiband Astronomical Time Series}",
    journal = {\apj},
    year = {2015},
    volume = {812},
    number = {1},
    eid = {18},
    doi = {10.1088/0004-637X/812/1/18}
}

@article{Astropy22,
    author = {{Astropy Collaboration} and {Price-Whelan}, Adrian M. and {Lim}, Pey Lian and {Earl}, Nicholas and {Starkman}, Nathaniel and {Bradley}, Larry and {Shupe}, David L. and {Patil}, Aarya A. and {Corrales}, Lia and {Brasseur}, C. E. and et al.},
    title = "{The Astropy Project: Sustaining and Growing a Community-oriented Open-source Project and the Latest Major Release (v5.0) of the Core Package}",
    journal = {\apj},
    year = {2022},
    volume = {935},
    number = {2},
    eid = {167},
    doi = {10.3847/1538-4357/ac7c74}
}

@software{tinygp,
       author = {{Foreman-Mackey}, Daniel and {Yu}, Weixiang and {Yadav}, Sachin and {Reynolds Becker}, McCoy and {Caplar}, Neven and {Huppenkothen}, Daniela and {Killestein}, Thomas and {Tronsgaard}, Ren{\'e} and {Rashid}, Theo and {Schmerler}, Steve},
        title = "{dfm/tinygp: The tiniest of Gaussian Process libraries}",
         year = 2024,
        month = jan,
          eid = {10.5281/zenodo.10463641},
          doi = {10.5281/zenodo.10463641},
      version = {v0.3.0},
    publisher = {Zenodo},
       adsurl = {https://ui.adsabs.harvard.edu/abs/2024zndo..10463641F}
}

@ARTICLE{Esposito26,
       author = {{Esposito}, Julia and {Li}, Gongjie and {Wang}, Songhu},
        title = "{Unified Formation Channel of Hot and Warm Jupiters via Planet-Planet Scattering}",
      journal = {arXiv e-prints},
         year = 2026,
        month = mar,
          eid = {arXiv:2603.22409},
        pages = {arXiv:2603.22409},
          doi = {10.48550/arXiv.2603.22409},
archivePrefix = {arXiv},
       eprint = {2603.22409},
 primaryClass = {astro-ph.EP},
       adsurl = {https://ui.adsabs.harvard.edu/abs/2026arXiv260322409E}
}

@ARTICLE{Fairnington26,
       author = {{Fairnington}, Tyler R. and {Dong}, Jiayin and {Huang}, Chelsea X. and {Nabbie}, Emma and {Zhou}, George and {Wright}, Duncan and {Collins}, Karen A. and {Ciardi}, David and {Jenkins}, Jon M. and {Latham}, David W. and {Ricker}, George and {Quinn}, Samuel N. and {Seager}, Sara and {Shporer}, Avi and {Vanderspek}, Roland and {Winn}, Joshua N. and {Barkaoui}, Khalid and {Bieryla}, Allyson and {Buchhave}, Lars and {Cheryasov}, Dmitry and {Christiansen}, Jessie and {Dressing}, Courtney and {Fukui}, Akihiko and {Garmash}, Alexey and {Giacalone}, Steven and {Hintz}, Eric G. and {Howell}, Steve B. and {Isogai}, Keisuke and {de Leon}, Jerome and {Lillo-Box}, Jorge and {Murgas}, Felipe and {Narita}, Norio and {Nielsen}, Louise D. and {Palle}, Enric and {Rabus}, Markus and {Rackham}, Benjamin V. and {Schwarz}, Richard P. and {Srdoc}, Gregor and {Stephens}, Denise C. and {Wang}, Gavin and {Watanabe}, Noriharu and {Wilkin}, Francis P. and {Williams}, Joe},
        title = "{The Orbital Eccentricity--Radius Distribution for Warm, Single Planets in TESS}",
      journal = {arXiv e-prints},
         year = 2026,
        month = feb,
          eid = {arXiv:2602.20015},
        pages = {arXiv:2602.20015},
          doi = {10.48550/arXiv.2602.20015},
archivePrefix = {arXiv},
       eprint = {2602.20015},
 primaryClass = {astro-ph.EP},
       adsurl = {https://ui.adsabs.harvard.edu/abs/2026arXiv260220015F}
}

@ARTICLE{Rice22,
       author = {{Rice}, Malena and {Wang}, Songhu and {Wang}, Xian-Yu and {Stef{\'a}nsson}, Gu{\dj}mundur and {Isaacson}, Howard and {Howard}, Andrew W. and {Logsdon}, Sarah E. and {Schweiker}, Heidi and {Dai}, Fei and {Brinkman}, Casey and {Giacalone}, Steven and {Holcomb}, Rae},
        title = "{A Tendency Toward Alignment in Single-star Warm-Jupiter Systems}",
      journal = {\aj},
         year = 2022,
        month = sep,
       volume = {164},
       number = {3},
          eid = {104},
        pages = {104},
          doi = {10.3847/1538-3881/ac8153},
archivePrefix = {arXiv},
       eprint = {2207.06511},
 primaryClass = {astro-ph.EP},
       adsurl = {https://ui.adsabs.harvard.edu/abs/2022AJ....164..104R}
}

@ARTICLE{Wang24,
       author = {{Wang}, Xian-Yu and {Rice}, Malena and {Wang}, Songhu and {Kanodia}, Shubham and {Dai}, Fei and {Logsdon}, Sarah E. and {Schweiker}, Heidi and {Teske}, Johanna K. and {Butler}, R. Paul and {Crane}, Jeffrey D. and {Shectman}, Stephen and {Quinn}, Samuel N. and {Kostov}, Veselin and {Osborn}, Hugh P. and {Goeke}, Robert F. and {Eastman}, Jason D. and {Shporer}, Avi and {Rapetti}, David and {Collins}, Karen A. and {Watkins}, Cristilyn N. and {Relles}, Howard M. and {Ricker}, George R. and {Seager}, Sara and {Winn}, Joshua N. and {Jenkins}, Jon M.},
        title = "{Single-star Warm-Jupiter Systems Tend to Be Aligned, Even around Hot Stellar Hosts: No T $_{eff}${\textendash}{\ensuremath{\lambda}} Dependency}",
      journal = {\apjl},
         year = 2024,
        month = sep,
       volume = {973},
       number = {1},
          eid = {L21},
        pages = {L21},
          doi = {10.3847/2041-8213/ad7469},
archivePrefix = {arXiv},
       eprint = {2408.10038},
 primaryClass = {astro-ph.EP},
       adsurl = {https://ui.adsabs.harvard.edu/abs/2024ApJ...973L..21W}
}

@ARTICLE{Espinoza25,
       author = {{Espinoza-Retamal}, Juan I. and {Jord{\'a}n}, Andr{\'e}s and {Brahm}, Rafael and {Petrovich}, Cristobal and {Sedaghati}, Elyar and {Stef{\'a}nsson}, Gu{\dh}mundur and {Hobson}, Melissa J. and {Tala Pinto}, Marcelo and {Mu{\~n}oz}, Diego J. and {Boyle}, Gavin and {Leiva}, Rodrigo and {Suc}, Vincent},
        title = "{The Spin─Orbit Alignment of Eight Warm Gas Giant Systems}",
      journal = {\aj},
         year = 2025,
        month = aug,
       volume = {170},
       number = {2},
          eid = {70},
        pages = {70},
          doi = {10.3847/1538-3881/ade22e},
archivePrefix = {arXiv},
       eprint = {2412.08692},
 primaryClass = {astro-ph.EP},
       adsurl = {https://ui.adsabs.harvard.edu/abs/2025AJ....170...70E}
}

@ARTICLE{Schlaufman10,
       author = {{Schlaufman}, Kevin C.},
        title = "{Evidence of Possible Spin-orbit Misalignment Along the Line of Sight in Transiting Exoplanet Systems}",
      journal = {\apj},
         year = 2010,
        month = aug,
       volume = {719},
       number = {1},
        pages = {602-611},
          doi = {10.1088/0004-637X/719/1/602},
archivePrefix = {arXiv},
       eprint = {1006.2851},
 primaryClass = {astro-ph.EP},
       adsurl = {https://ui.adsabs.harvard.edu/abs/2010ApJ...719..602S}
}

@ARTICLE{Winn10,
       author = {{Winn}, Joshua N. and {Fabrycky}, Daniel and {Albrecht}, Simon and {Johnson}, John Asher},
        title = "{Hot Stars with Hot Jupiters Have High Obliquities}",
      journal = {\apjl},
         year = 2010,
        month = aug,
       volume = {718},
       number = {2},
        pages = {L145-L149},
          doi = {10.1088/2041-8205/718/2/L145},
archivePrefix = {arXiv},
       eprint = {1006.4161},
 primaryClass = {astro-ph.EP},
       adsurl = {https://ui.adsabs.harvard.edu/abs/2010ApJ...718L.145W}
}

@ARTICLE{WangWang26,
       author = {{Wang}, Xian-Yu and {Wang}, Songhu},
        title = "{Warm Sub-Saturns Orbiting Single Stars Are Spin-Orbit Aligned}",
      journal = {arXiv e-prints},
         year = 2026,
        month = jul,
          eid = {arXiv:2607.29558},
        pages = {arXiv:2607.29558},
          doi = {10.48550/arXiv.2607.29558},
archivePrefix = {arXiv},
       eprint = {2607.29558},
 primaryClass = {astro-ph.EP},
       adsurl = {https://ui.adsabs.harvard.edu/abs/2026arXiv260729558W}
}

@ARTICLE{WangWangBatygin26,
       author = {{Wang}, Xian-Yu and {Wang}, Songhu and {Batygin}, Konstantin},
        title = "{A Homogeneous Catalog of Rossiter-McLaughlin Systems: Distinct $e$-$λ$ Trends in Three Gas-Giant Mass Regimes}",
      journal = {arXiv e-prints},
         year = 2026,
        month = may,
          eid = {arXiv:2605.28719},
        pages = {arXiv:2605.28719},
          doi = {10.48550/arXiv.2605.28719},
archivePrefix = {arXiv},
       eprint = {2605.28719},
 primaryClass = {astro-ph.EP},
       adsurl = {https://ui.adsabs.harvard.edu/abs/2026arXiv260528719W}
}

@ARTICLE{WangWangOng26,
       author = {{Wang}, Xian-Yu and {Wang}, Songhu and {Ong}, J.~M. Joel},
        title = "{Unified Kraft Break at {\ensuremath{\sim}}6500 K: A Newly Identified Single-star Obliquity Transition Matches the Classical Rotation Break}",
      journal = {\apjl},
         year = 2026,
        month = jan,
       volume = {996},
       number = {1},
          eid = {L7},
        pages = {L7},
          doi = {10.3847/2041-8213/ae21c5},
archivePrefix = {arXiv},
       eprint = {2511.15610},
 primaryClass = {astro-ph.EP},
       adsurl = {https://ui.adsabs.harvard.edu/abs/2026ApJ...996L...7W}
}

@ARTICLE{Nabbie26,
       author = {{Nabbie}, Emma and {Huang}, Chelsea X. and {Wittenmyer}, Robert A. and {Zhou}, George},
        title = "{Transit-timing Variations in TESS: A Catalog from the First 5 yr}",
      journal = {\apjs},
         year = 2026,
        month = jul,
       volume = {285},
       number = {1},
          eid = {31},
        pages = {31},
          doi = {10.3847/1538-4365/ae7a34},
archivePrefix = {arXiv},
       eprint = {2606.17218},
 primaryClass = {astro-ph.EP},
       adsurl = {https://ui.adsabs.harvard.edu/abs/2026ApJS..285...31N}
}

@ARTICLE{Collins17,
       author = {{Collins}, Karen A. and {Kielkopf}, John F. and {Stassun}, Keivan G. and {Hessman}, Frederic V.},
        title = "{AstroImageJ: Image Processing and Photometric Extraction for Ultra-precise Astronomical Light Curves}",
      journal = {\aj},
         year = 2017,
        month = feb,
       volume = {153},
       number = {2},
          eid = {77},
        pages = {77},
          doi = {10.3847/1538-3881/153/2/77},
archivePrefix = {arXiv},
       eprint = {1701.04817},
 primaryClass = {astro-ph.IM},
       adsurl = {https://ui.adsabs.harvard.edu/abs/2017AJ....153...77C}
}

@ARTICLE{Zechmeister09,
       author = {{Zechmeister}, M. and {K{\"u}rster}, M.},
        title = "{The generalised Lomb-Scargle periodogram. A new formalism for the floating-mean and Keplerian periodograms}",
      journal = {\aap},
         year = 2009,
        month = mar,
       volume = {496},
       number = {2},
        pages = {577-584},
          doi = {10.1051/0004-6361:200811296},
archivePrefix = {arXiv},
       eprint = {0901.2573},
 primaryClass = {astro-ph.IM},
       adsurl = {https://ui.adsabs.harvard.edu/abs/2009A&A...496..577Z}
}
